# Versatile Parallel Image Processing with Single-Chip Optical Processor

Yan Zhang[1,2], Chenyi Tian[1,2], Ruizhe Zhao[1,2], Jianghong Liu[1,2], Yongyao Yin[1,2], Chen Zhou[1,2], Guangzhou Geng[3], Xin Li[1,2], Xiaowei Li[4], Yongtian Wang[1,2] and Lingling Huang[1,2] *

[1]Beijing Engineering Research Center of Mixed Reality and Advanced Display, MIIT Key Laboratory of Photonics Information Technology, School of Optics and Photonics, Beijing Institute of Technology, Beijing 100081, China

[2]National Key Laboratory on Near-surface Detection, Beijing, 100072, China.

[3]Beijing National Laboratory for Condensed Matter Physics, Institute of Physics, Chinese Academy of Sciences, Beijing 100191, China

[4]Laser Micro/Nano-Fabrication Laboratory, School of Mechanical Engineering, Beijing Institute of Technology, Beijing 100081, China

*Correspondence: huanglingling@bit.edu.cn

## Abstract

In electronic vision systems, applying multiple digital image processing operators can increase processing latency and energy consumption. Optical computing exploits light propagation for parallel analog processing, yet existing optical image processors often rely on bulky setups and support only a limited range of functions in parallel. By jointly modulating complex amplitude and wave vector, we tailor the point spread function (PSF) in each diffraction order to the desired image processing operation, allowing each channel to perform the corresponding optical convolution. Our design monolithically integrates bright field imaging and six image processing operations, including edge detection, denoising and embossed rendering, onto a single chip, enabling parallel optical convolution through diffraction multiplexed channels. Experiments confirm that the designed image processing functions are realized simultaneously in a single pass, with the bright field channel retained. In principle, the design can be extended to $M \times N$ channels distributed across two-dimensional diffraction orders. We further demonstrate parallel image processing of a dynamic target and a biological specimen and integrate the metasurface into a compact image processing system. This approach could enable portable microscopes and cameras to perform task-specific optical analog computation during image acquisition.

## Introduction

The rapid advancement of biomedical imaging[1–3], autonomous driving[4,5], and remote sensing[6–8] requires image processing as the core performance driver for complex electro-optical systems. Depending on the task, processing can improve image quality or highlight features relevant to subsequent analysis. Deep learning technologies dominate intelligent processing solutions[9–12] but encounter three critical bottlenecks in real-time massive data handling: layered computational delays, exponentially growing energy demands, and inefficient hardware resource utilization. These challenges become more pronounced when multiple image processing operations are implemented electronically, particularly in time-sensitive applications. In this context, optical analog computing, leveraging inherent physical phenomena such as spatial light propagation and interference, emerges as a transformative paradigm[13]. Whereas conventional electronic methods first digitize sensor signals and then process images on a computer, potentially increasing latency when multiple operations are applied, optical computing processes spatial information in parallel during light propagation before detection[14–16]. These properties motivate optical image processing architectures that shift part of the computational workload from electronic hardware to light propagation, offering a potential route to lower processing latency and electronic power consumption.

Conventional optical systems, such as the 4f spatial filtering configuration, leverage multiple lenses and spatial filters to perform Fourier transform and frequency-domain filtering operations[17,18], demonstrating high parallelism and ultralow latency in image processing tasks like edge detection, image enhancement, and pattern recognition. However, their bulky physical footprint, redundant discrete components, stringent alignment requirements between Fourier lenses, and limited functional versatility severely restrict practical deployment in real-world scenarios. Recent advancements in nanophotonics offer transformative opportunities for miniaturized optical processors. Metasurfaces leverage subwavelength-scale elements to tailor light's wavefront through simultaneous control of amplitude[19,20], phase[21,22], polarization[23–26], and orbital angular momentum[27–30]. These nanostructured platforms perform analog optical computation of spatial derivatives[31–33], achieving edge extraction within subwavelength-scale devices. Current metasurface-based optical computing predominantly relies on mechanisms such as spin Hall effect[34,35], differential interference contrast[36], phase modulation via vortex filters[37,38] and angular response to achieve spatial differential operations[39–41]. These methods demonstrate the effectiveness of metasurfaces in specific optical computing tasks, but are fundamentally constrained in functional scalability. Meanwhile, despite incorporating dynamic reconfiguration techniques such as polarization multiplexing[42–45] and phase-change materials[46,47], metasurface image processors remain largely focused on differential computation and conventional bright field imaging, with some implementations relying on alternation between these modes. This limited functional scope constrains the simultaneous implementation of more diverse image processing operations in practical applications.

In a linear shift-invariant imaging system, the point spread function (PSF) characterizes the response to a point source and serves as the convolution kernel governing image formation[48]. Traditional PSF engineering leverages lens assemblies to regulate core imaging quality—correcting aberrations and optimizing resolution—while static phase plates superimpose specialized functionalities like vortex filtering or astigmatism for task-specific enhancements[49–51]. This synergistic approach enhances key metrics such as diffraction-limited resolution but remains confined to static functionality hybridization: Lens groups optimize physical imaging quality yet cannot transcend fixed optical operations, while phase plates merely append predefined processing modes. Consequently, the dual constraint fundamentally precludes arbitrary PSF customization, resulting in functionally impoverished systems incapable of adapting to diverse computational tasks beyond basic imaging enhancement and limited feature extraction.

To address these constraints, engineering the PSF for a desired convolution operation enables image processing to be performed during optical propagation. Recently, a novel metasurface-based image processing approach by engineering the PSF has been proposed. Such a method leverages the precisely designed metasurface to achieve edge detection, spatial differentiation, and denoising functionality in image processing[52,53]. Nevertheless, these PSF-based approaches have predominantly addressed individual image processing functions, while multiplexing functionally diverse operations within a single device for simultaneous processing remains limited. The unexploited capacity of PSF engineering through multiple parameter modulation of light remains a fundamental constraint. These limitations motivate the integration of diverse image processing operations into a single optical processor capable of simultaneously generating distinct processed images of the same target without hardware replacement.

In this paper, we propose a multifunctional parallel all-optical image processor leveraging PSF-engineered complex-amplitude modulation based on metasurface, which integrates multiple image processing functionalities into a single chip while preserving the original image information, as shown in Figure 1a. Such metasurface encodes different functional convolution operators into distinct diffraction orders and achieves simultaneous complex amplitude and wave vector modulation through designed dual-phase supercell units, thereby enabling parallel implementation of bright field imaging and six image processing operations, including edge detection, edge enhancement, denoising, noise-robust edge detection, motion blur simulation, and embossed rendering. Furthermore, by incorporating a hyperbolic phase profile for lens functionality, the design combines Fourier transformation and image processing capabilities within a single device, as illustrated in Figure 1b. Experimental results demonstrate the processor’s broadband, real-time parallel processing performance. Compared with conventional systems that use multiple lenses, the proposed design integrates imaging and parallel optical image processing in a compact device, providing a basis for future imaging systems that require multiple processed images of the same scene.

## Results

The Abbe-Porter experiment, a seminal work in Fourier optics and computational imaging, first revealed the profound connection between optical imaging and spatial frequency filtering, serving as a prototypical example of modern image processing techniques. In Fourier optics theory, linear shift-invariance requires imaging systems to satisfy two interrelated conditions. This property dictates that the system’s total response must first constitute a linear superposition of individual point-source responses, while simultaneously demanding that these point-source responses maintain identical spatial distributions, herein referred to as the PSF, across all spatial positions. The resulting image-plane field distribution $U_i(x_i, y_i)$ is given by the convolution of the object-plane complex amplitude $U_0(x_0, y_0)$ with the system's PSF, where $U_0(x_0, y_0)$ corresponds to the object-plane image field.

$$U_i(x_i, y_i) \propto U_0(\frac{x_0}{M}, \frac{y_0}{M}) \otimes PSF \tag{1}$$

where $\otimes$ denotes the convolution operator, $M$ represents the lateral magnification of the imaging system. The spatial characteristics of the system PSF are rigorously defined by the inverse Fourier transform of the frequency-domain filter function $H(k_x, k_y)$, expressed as:

$$PSF = \frac{1}{(\lambda d_i)^2} \iint P(u,v) \exp\left[-i \frac{2\pi}{\lambda d_i} (u x_i + v y_i)\right] du dv \otimes \mathcal{F}^{-1}\{H(k_x, k_y)\} \tag{2}$$

where $\lambda$ denotes the wavelength of the imaging light source, $d_i$ represents the object distance of the imaging system, $P(u,v) = A(u,v)\exp[i\varphi(u,v)]$ is the pupil function defined at spatial coordinates $(u,v)$ on the pupil plane with $A(u,v) \in [0,1]$ describing the amplitude transmittance profile, $\varphi(u,v)$ denoting the quadratic phase modulation $-\pi(u^2 + v^2)/(\lambda f_2)$, the focal length $f_2$ and $\mathcal{F}^{-1}$ denotes the inverse Fourier transform operator. This relationship shows that frequency-domain modulation at the Fourier plane shapes the spatial response of the PSF. Building on this principle, active engineering of the frequency-domain response $H(k_x, k_y)$ enables precise control over the spatial properties of the PSF. By strategically tailoring $H(k_x, k_y)$, the optical imaging system can be transformed into a physical-domain image processing operator capable of executing predefined computational tasks during light propagation. This approach effectively decouples the system’s processing functionality from its physical architecture, establishing a universal framework for designing task-specific optical processors through PSF engineering. A detailed mathematical derivation based on angular spectrum propagation is provided in Supplementary Materials S1 and S2.

By engineering the PSF as task-specific spatial kernel operators, optical systems gain versatile image processing capabilities. Figure 1a demonstrates the optical implementation of a multifunctional metasurface enabling parallel image processing. The system employs complex-amplitude and wave vector modulation to precisely control two-dimensional diffraction orders, achieving multitask optical processing via diffraction multiplexing. Accordingly, seven target imaging and image processing operators are assigned to distinct diffraction orders, with the PSF of each channel designed to realize the corresponding operation. In the continuous spatial domain, these operators are defined as

$$
\begin{aligned}
&\{\delta(x,y),\ \frac{\partial^2}{\partial x^2}+\frac{\partial^2}{\partial y^2},\ \frac{\partial^2}{\partial x^2}+\frac{\partial^2}{\partial y^2}+k_1,\ \frac{1}{2\pi\sigma^2}e^{-\frac{x^2+y^2}{2\sigma^2}}, \\
&\frac{x^2+y^2-2\sigma^2}{\sigma^4}e^{-\frac{x^2+y^2}{2\sigma^2}},\ \frac{1}{T}\int_0^T \delta(x-v_x t, y-v_y t)dt,\ \frac{\partial}{\partial x}+\frac{\partial}{\partial y}+k_2\}
\end{aligned}
\tag{3}
$$

These operations are implemented in distinct diffraction orders through the corresponding engineered PSFs. The bright field imaging channel preserves scene integrity via diffraction-limited PSF. Simultaneously, three independent image processing operators act on the object-plane image: the Laplacian edge detection operator performs second-order differentiation for high-frequency edge enhancement, the boundary enhancement operator selectively accentuates edges while preserving intra-region information, and the Gaussian denoising operator suppresses intensity-varying noise points through spatial filtering. Further expanding functional capabilities, diverse hybrid operators demonstrate versatile image processing: the Laplacian of Gaussian concurrently sharpens edges and suppresses noise; the embossed-rendering operator with asymmetric PSF enhances 3D morphology through grayscale gradients; the motion-blur operator creates controllable effects via trajectory-specific PSF responses. This design architecture spans from fundamental bright field imaging to computational image processing operators, with complete theoretical derivations and implementation details provided in Supplementary Materials S3.

The core methodology of the aforementioned parallel multifunctional optical image processing originates from an extension of classical Dammann grating diffraction properties. The Dammann grating generates predetermined diffraction orders through periodic phase transitions[54]. In this study, we extend its diffraction-order separation capability into complex-amplitude-modulated functional encoding. As illustrated in Figure 2, convolution kernels for edge enhancement, denoising, and other image processing tasks are discretized and then Fourier transformed to obtain the corresponding frequency domain response functions $H_{mn} = A_{mn} \exp(i\varphi_{mn})$, where $A_{mn}$ and $\varphi_{mn}$ represent the amplitude and phase modulation for the $(m,n)$ diffraction order. These functions are then encoded into specific diffraction orders by superimposing phase profiles $\exp[i(2\pi mu / D_x + 2\pi nv / D_y)]$ corresponding to different wave vectors, where $D_x$ and $D_y$ denote grating periods along orthogonal axes. A composite transmission function is constructed via linear superposition:

$$T_{meta1} = \sum_{(m,n) \in U} C_{mn} \times A_{mn} \exp(i\varphi_{mn}) \times \exp[i(m \frac{2\pi}{D_x} x + n \frac{2\pi}{D_y} y)] \tag{4}$$

Here, $m$ and $n$ denote the diffraction orders along two orthogonal spatial dimensions. The diffraction order set $U = \{(-2, -1), (-2, 1), (0, -2), (0, 0), (0, 2), (2, -1), (2, 1)\}$ spans seven distinct regions in the spatial frequency domain. The grating features identical periods $D_x = D_y = 12$ μm, with each period comprising a 15×15 supercell lattice. Designed for $\lambda = 800$ nm, this architecture achieves NA=0.377 across a ±11.07° field-of-view while maintaining diffraction-limited performance. The energy weighting coefficients $C_{mn}$ are chosen to compensate for operator-dependent differences in output intensity and are normalized such that $\sum(C_{mn})^2=1$, yielding comparable image intensities across the functional channels.

The designed metasurface through simultaneous complex-amplitude and wave vector modulation, positioned at the Fourier plane of the imaging system, tailors the system’s PSF into multi-diffraction-order distribution. This configuration enables multidimensional image processing—including bright field imaging, edge detection, edge enhancement, denoising, noise-robust edge detection, motion blur simulation, and embossed-rendering—to be executed simultaneously within a single optical exposure, achieving unprecedented parallelism in analog optical computing.

Successful PSF manipulation requires metasurface with complex-amplitude control. As shown in Figure 3a, we achieve this through dual-polarization Pancharatnam-Berry phase nanopillars that independently tailor phase and amplitude for transmission function synthesis. Each supercell comprises two geometrically phase-tunable nanopillars aligned along distinct orientations, with their rotation angles $\theta_1$ and $\theta_2$ defined as the azimuthal angles of the nanopillar long axes relative to the lattice’s $x$-axis. Leveraging the PB phase principle—where the rotation angle $\theta$ induces a phase shift $\varphi_{PB} = 2\theta$ for circularly polarized light—the local complex amplitude is jointly controlled by tailoring the azimuthal angle pairs $(\theta_1, \theta_2)$[21,55–57]. Specifically, the two nanopillar orientations impart PB phases $\varphi_1 = 2\theta_1$, $\varphi_2 = 2\theta_2$, to their converted fields. The coherent superposition of these fields in the selected polarization channel controls the resulting amplitude, as described by Eq. (5). This dual-nanopillar configuration enables independent control of the real and imaginary components of the complex transmission coefficient, thereby mapping arbitrary spatial kernel functions of $A\exp(i\varphi)$ onto the metasurface with subwavelength resolution.

$$\begin{cases} A(x, y) = \cos(\theta_1 - \theta_2) \\ \varphi(x, y) = \theta_1 + \theta_2 \end{cases} \tag{5}$$

In the supercell design, $\theta_1$ and $\theta_2$ denote the azimuthal angles of two arranged nanopillar arrays. By employing an algebraic inverse-design approach to solve for the angular pairs $(\theta_1, \theta_2)$ corresponding to the target complex amplitude under the constraint $\arccos(A) \in [0, \pi/2]$, precise mapping of both phase $\varphi \in [0, 2\pi]$ and amplitude $A \in [0, 1]$ is achieved. In contrast to conventional amplitude modulation strategies that rely on discrete nanopillar geometry or size variations, our method enables continuous and deterministic amplitude control through purely angular rotation of nanopillars.

The proposed metasurface consists of a periodic array of amorphous silicon nanobricks (Figure 3a). Each unit cell incorporates a rectangular nanopillar with a height of 600 nm and a subwavelength lattice period of 400 nm. Rigorous coupled-wave analysis (RCWA) simulations are conducted to optimize the nanopillar dimensions, yielding an optimal width of 130 nm and length of 220 nm. Leveraging the high refractive index of amorphous silicon at 800 nm wavelength, this design achieves near-unity polarization conversion efficiency. Through systematic optimization of nanopillar dimensions, we identify an optimal geometry that achieves over 95% polarization conversion efficiency (PCE) as a nano-scale half-wave plate. The width and length analysis in Figure 3b confirms this design’s superior performance for orthogonal polarization conversion. The fabricated metasurface prototype (960 μm × 960 μm) exhibits structural uniformity across the entire area, as confirmed by the optical micrograph and top-view SEM image in Figure 3c. The metasurface, fabricated via electron-beam lithography and reactive ion etching, implements complex-amplitude modulation through a supercell-based architecture.

The metasurface’s complex-amplitude modulation capability for multifunctional image processing is confirmed by measuring the system’s PSF at 800 nm, as detailed in Supplementary Materials S4. Figure 3d displays the experimentally measured PSF intensity results, confirming the metasurface’s capability to generate image processing kernels through direct optical characterization. Figure 3e further validates the precise diffraction energy control by comparing theoretical and experimental normalized energy weights $(C_{mn})^2$ of distinct diffraction orders. The agreement between the measured and calculated intensity distributions supports the designed energy allocation among the seven diffraction orders.

To validate the physical implementation of multifunctional image processing capabilities in the metasurface system, a measurement setup is constructed as illustrated in Figure 4a. A collimated coherent beam is converted to circularly polarized light via a circular polarizer, uniformly illuminating a transmissive object. The object’s spatial spectrum is projected by an imaging lens onto the metasurface at the Fourier plane. After being modulated by the metasurface, the light passes through another circular polarizer with opposite handedness to suppress background noise, ultimately generating the processed image directly on the CMOS. This setup achieves direct optical computation of object features, bypassing conventional digital post-processing.

A "ginkgo leaf"-shaped mask is employed as the transmissive object. To systematically characterize the performance of the Laplacian of Gaussian (LoG) operator and Gaussian denoising operator, spatially randomized salt-and-pepper noise (interleaved dark spots and bright speckles) is intentionally introduced on the left half of the mask. Specifically, dark spots are embedded within the left half of the ginkgo leaf pattern, while bright speckles occupy the peripheral regions, with detailed noise presentation provided in Supplementary Materials S5. The object is positioned at an object distance $d_1$ from the imaging lens, with the CMOS detector placed at an image distance $d_2$, satisfying the Gaussian imaging condition $1/d_1+1/d_2=1/f_1$, where $f_1$ denotes the focal length of the imaging lens. Figure 4b displays the original imaging target of the transmissive sample. The metasurface-enabled parallel image processing capabilities are functionally validated against this baseline.

The multifunctional processing capabilities of the metasurface are further examined through systematic evaluation via numerical simulations and experimental characterization. As demonstrated in Figure 4c (simulation) and Figure 4d (experiment), the metasurface simultaneously encodes six distinct image-processing functionalities across six diffraction orders: edge detection, edge enhancement, denoising, motion blur simulation, embossed-rendering, and noise-robust edge detection, while preserving the original input image in the central zeroth-order diffraction. This result highlights the metasurface’s exceptional flexibility in spatially selective frequency-domain modulation.

For quantitative comparison of operator performance, normalized grayscale intensity profiles along dashed lines in each processed image (Figure 4e) are analyzed. First, the original bright field imaging result exhibits spiky fluctuations in its grayscale curve over a smooth background, primarily due to salt-and-pepper noise characterized by impulsive black-and-white artifacts, establishing a rigorous baseline for denoising evaluation. In edge detection, the second-derivative operator effectively extracts edge features but amplifies noise-induced artifacts in non-edge regions. In contrast, the Laplacian of Gaussian (LoG) operator with Gaussian pre-smoothing significantly suppresses noise interference at the cost of reduced edge sharpness, revealing a fundamental trade-off between noise robustness and edge localization accuracy. Systematic experiments using a patterned mask demonstrate that optimal denoising and noise-robust edge detection require specific parameter optimization, with edge resolution further influenced by key imaging parameters. Detailed analyses are provided in Supplementary Materials S5.

For feature enhancement, the edge-enhancement operator amplifies contour details by superimposing edge signals with the original image, while the embossed-rendering operator generates pseudo-3D effects via lateral intensity gradients. Notably, both operators retain background grayscale information in non-edge regions, confirming their non-binary, analog processing nature. Motion blur simulation introduces directional gradient fading, producing smoother edge transitions compared to the abrupt intensity changes of the original image. Collectively, these results demonstrate that engineering the metasurface’s complex transmission function enables integrated multifunctional image processing — including noise filtering, contour sharpening, and dynamic effect emulation — within a single ultrathin platform. This work establishes a novel paradigm for designing optical computing devices through spatially engineered meta-optics.

Note that lens factor can also be directly integrated into the metasurface phase profile, enabling a single device to concurrently perform focusing and image processing (Supplementary Materials S6). Building upon this principle, we developed a miniaturized prototype (with dimensions of 4.5 cm× 4.5 cm× 5 cm) that integrates a CMOS sensor, circular polarizers, a multifunctional image-processing metasurface, and a sample holder, providing a more compact configuration than a conventional multi-lens 4f system. Figure 5b displays the internal structure of our device and highlights the fabricated metasurface for image processing. By combining the metasurface with geometric phase design and circular polarizers, the system effectively removes unmodulated background light, ensuring precise and uniform image processing performance.

Furthermore, our device exhibits remarkable real-time dynamic image processing capabilities. This capability is experimentally validated under continuous target motion, with all processing channels maintaining simultaneous operation and supporting high-frame-rate image processing, as shown in Supplementary Video and the six representative frames in Figure 5a. Additionally, experiments on real biological samples including onion epidermal cells confirm the system's ability to perform parallel multifunctional processing directly on complex real-world specimens (Figure 5c-5e). In microscopy, edge detection can complement bright field imaging by highlighting cellular boundaries, potentially aiding visual assessment of biological specimens, while the other processing channels may support applications in image enhancement and stylized visual rendering.

Next, broadband characterization across the 680-960 nm spectral range confirms stable multifunctional performance, with all seven operators maintaining consistent processing fidelity under wavelength variations. The field of view exhibits a wavelength-dependent expansion trend that is systematically analyzed in Supplementary Materials S7.

## Discussion

A single planar metasurface multiplexes distinct PSFs across diffraction orders to produce a bright field image and six processed views of the same scene in parallel. Simultaneous execution of these operations was verified with a patterned target and further demonstrated in separate experiments with a dynamic target and a biological specimen. The architecture was also implemented in a compact imaging system by integrating a lens phase into the metasurface.

Beyond the edge detection and denoising reported in previous metasurface studies, we experimentally demonstrate embossed rendering and other image processing operations commonly performed digitally. To realize these operations optically, we synthesize the corresponding PSFs through independent control of amplitude and phase with dual PB-phase nanopillar units. For the task evaluated in Supplementary Materials S8, this optical implementation has a substantially lower estimated energy cost than the digital implementations considered. The same design principle could extend to an $M \times N$ array of functional channels, with kernels tailored to tasks ranging from highlighting structural features and local textures in biomedical imaging and optical inspection to creating stylized effects in graphics.

## Data availability

The Source data are available from the corresponding author upon request.

## Acknowledgement

We acknowledge the funding provided by the National Natural Science Foundation of China (U26A20159), Scientific Research Innovation Capability Support Project for Young Faculty (SRICSPYF-ZY2025004), National Science Fund for Distinguished Young Scholars program (52325505), Beijing Natural Science Foundation (JQ24028) and Beijing Nova Program (20250484994).

## Author Contributions

L.H. and Y.Z. proposed the idea. L.H. C.T. and Y.Z. conducted pattern designs and numerical simulations. G.G., X.L. fabricated the samples. L.H., R.Z., Y.Y., X.L. and Y.Z. performed the experimental measurements. L.H., C.Z., and Y.Z. prepared the manuscript. L.H., X.L. and Y.W. supervised the overall projects. All the authors analyzed the data and discussed the results.

## Competing interests

The authors declare no conflicts of interest.

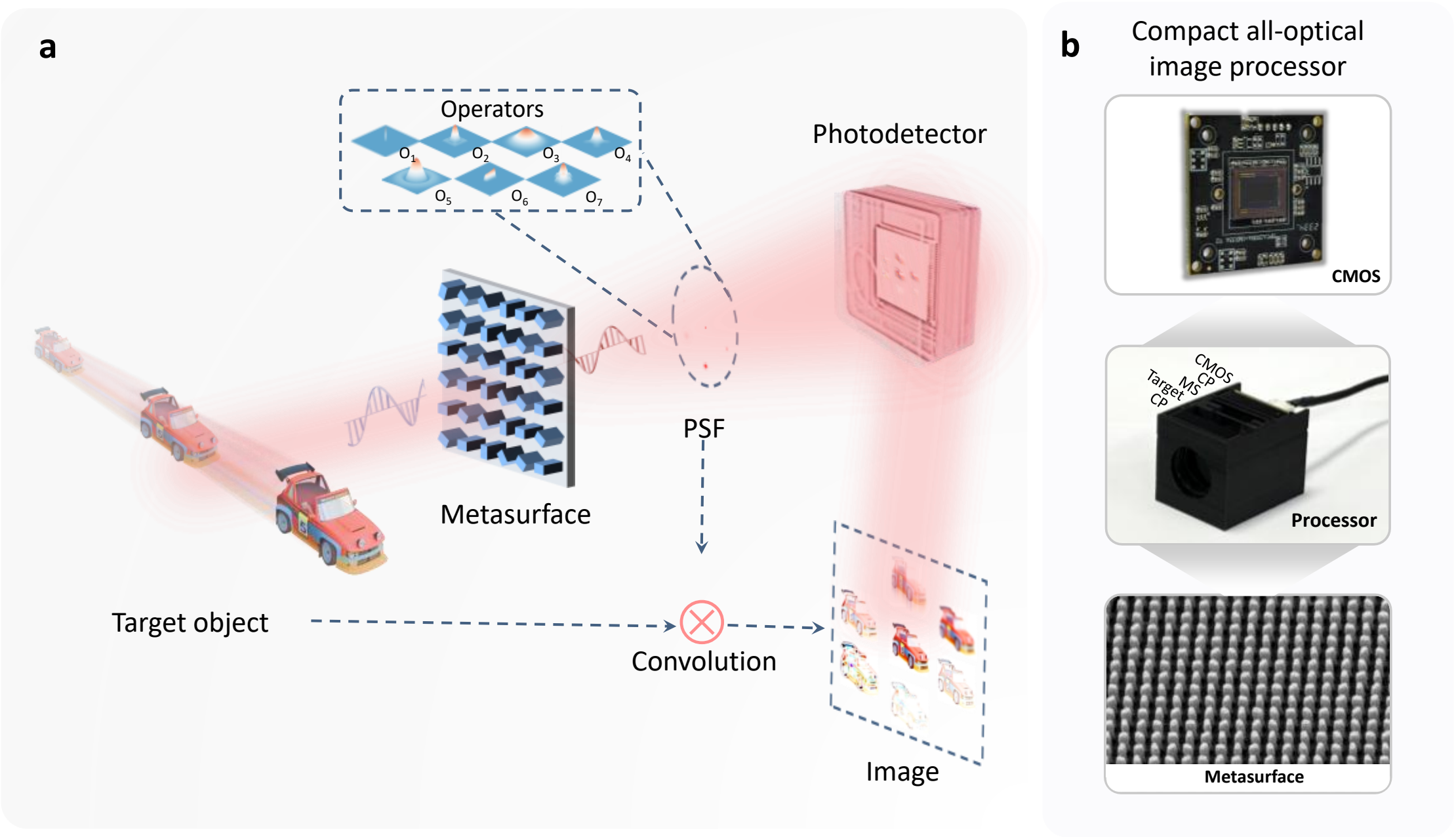

**Figure 1. Schematic and physical implementation of the compact all-optical image processor based on dielectric metasurfaces.** (a) The demonstrated metasurface encodes seven types of optical processing operators into distinct diffraction orders, achieving functional light-path sorting via spatial frequency-domain modulation. Core processing functionalities—including the bright field imaging, edge detection, edge enhancement, denoising, noise-robust edge detection, embossed-rendering, and motion blur operators—are selected as validation targets. After modulation by the metasurface, the imaged object displays processed results corresponding to all seven operators at the imaging plane. (b) Physical components of the compact all - optical image processor: CMOS sensor, processor, and the fabricated dielectric metasurface.

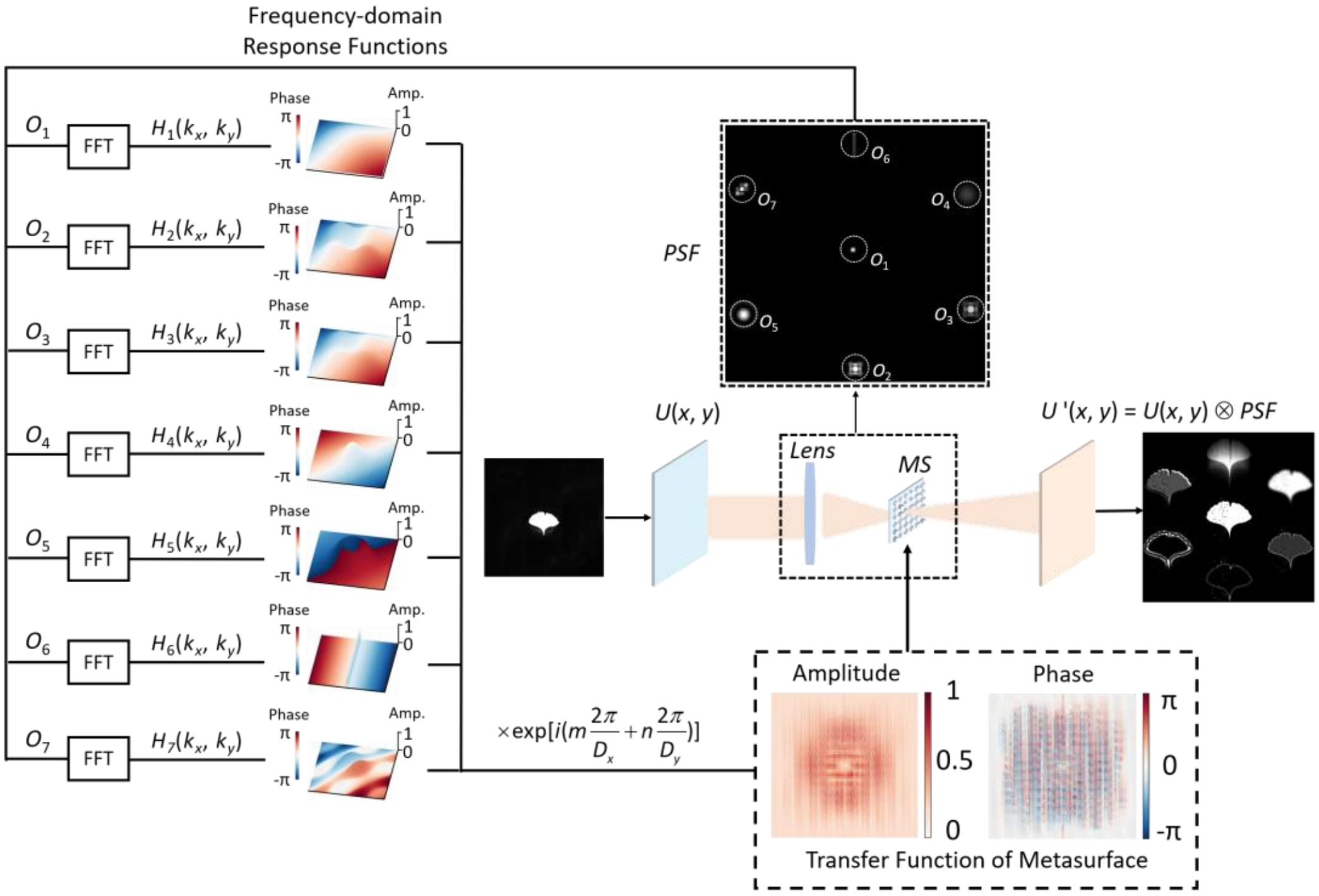

**Figure 2. Methodology for Metasurface Transfer Function Synthesis.** The seven predefined operators include $O_1$ for bright field imaging and $O_2$ to $O_7$ for image processing, all transformed via Fast Fourier Transform (FFT) into corresponding frequency-domain transfer functions $H_1$ to $H_7$. Encoded in the metasurface, these transfer functions modulate input image $U(x, y)$ in the optical system. The resulting output image $U'(x, y)$ simultaneously fulfills all seven target functionalities, thereby demonstrating parallel multifunctional processing.

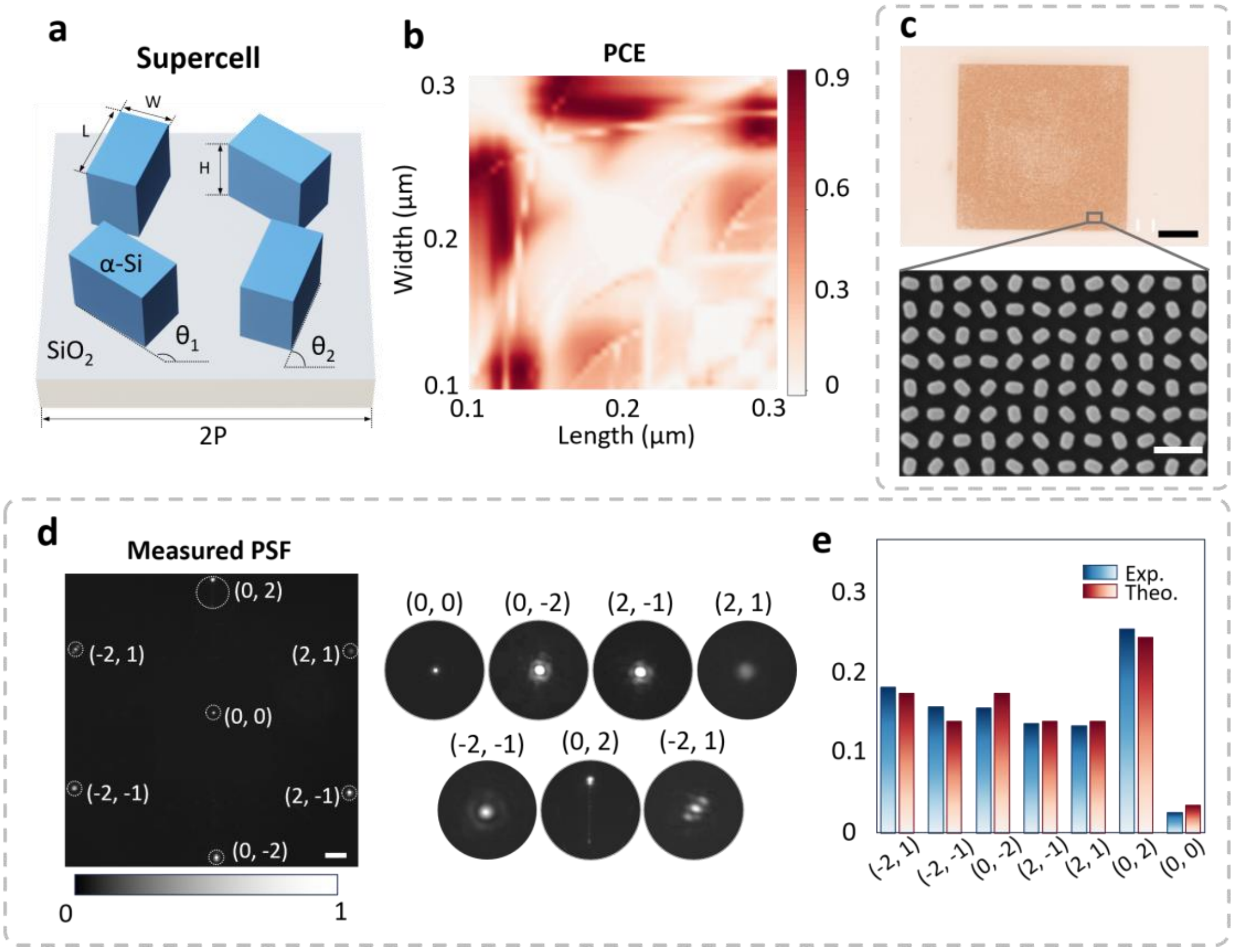

**Figure 3. Design and characterization of the metasurface.** (a) Schematic of the metasurface composed of rectangular α-Si nanopillars on a silica substrate, with unit cell dimensions: length L=220 nm, width W=130 nm, height H=600 nm, and periodicity P=400 nm. (b) Simulated polarization conversion efficiency (PCE) of geometric-phase nanopillars by sweeping nanopillar length (L=0.1~0.3 μm) and width (W=0.1~0.3 μm) in 0.005 μm increments. (c) The optical micrograph of the fabricated metasurface and top-view scanning electron microscope (SEM) image. Scale bars: 200 μm in the optical image and 1 μm in the SEM image. (d) Experimentally measured PSF of the imaging system integrated with the metasurface at $\lambda$ = 800 nm. Scale bars: 20 μm. (e) Experimental versus theoretical relative PSF intensity distributions for seven diffraction orders: experimental value (blue bars) and theoretical value (red bars).

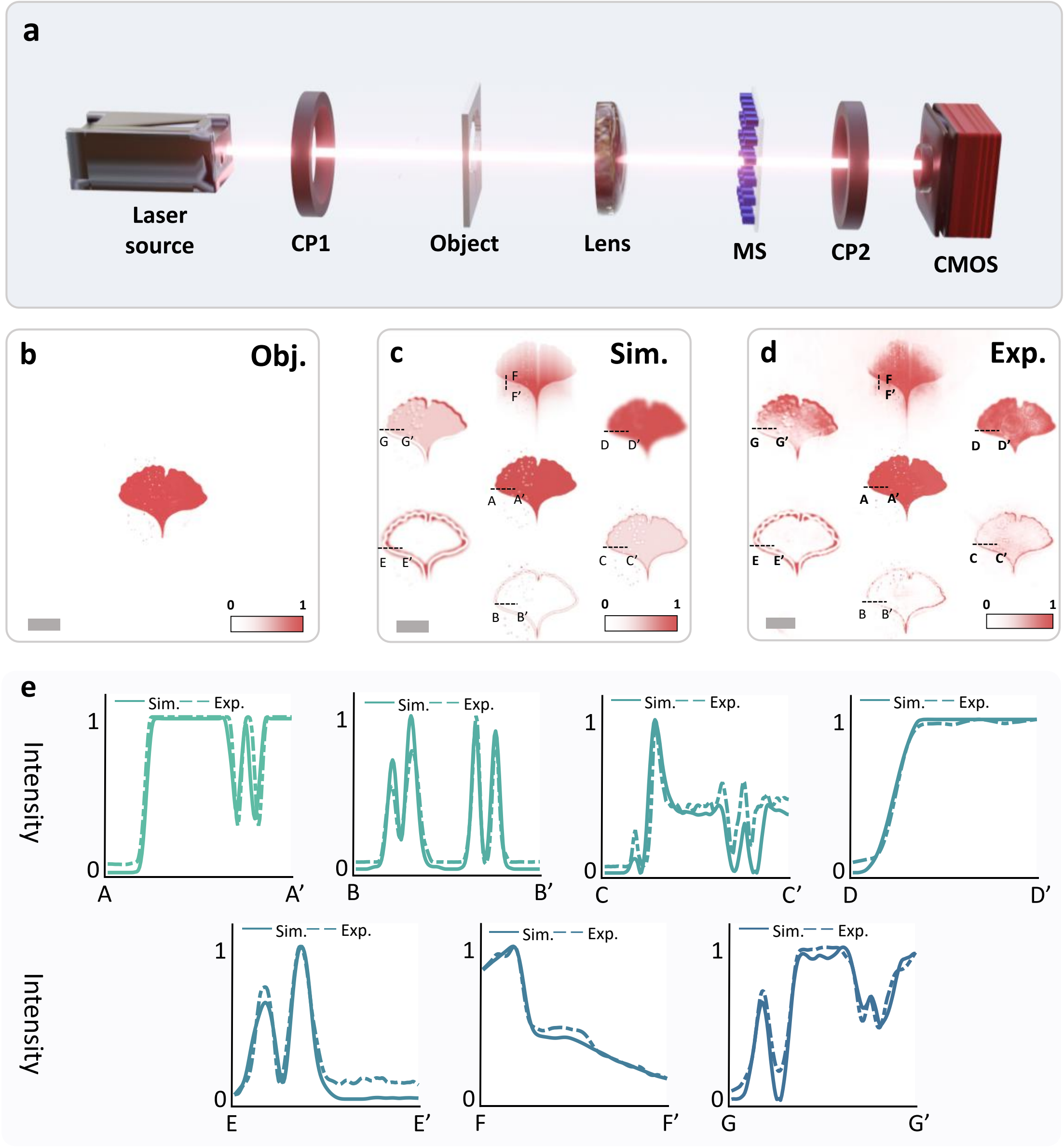

**Figure 4. Metasurface-enabled image processing: Simulation and experiment.** (a) Schematic of the metasurface based image processing measurement setup. (b) Raw image of the target "ginkgo leaf" without metasurface. Scale bars: 200 μm. (c) Simulated processed image showing bright field imaging and six image processing operations. Scale bars: 200 μm. (d) Experimental result corresponding to (c). Scale bars: 200 μm. (e) Normalized intensity profiles along dashed lines in (c, d): simulation (solid) vs. experiment (dashed), validating metasurface performance.

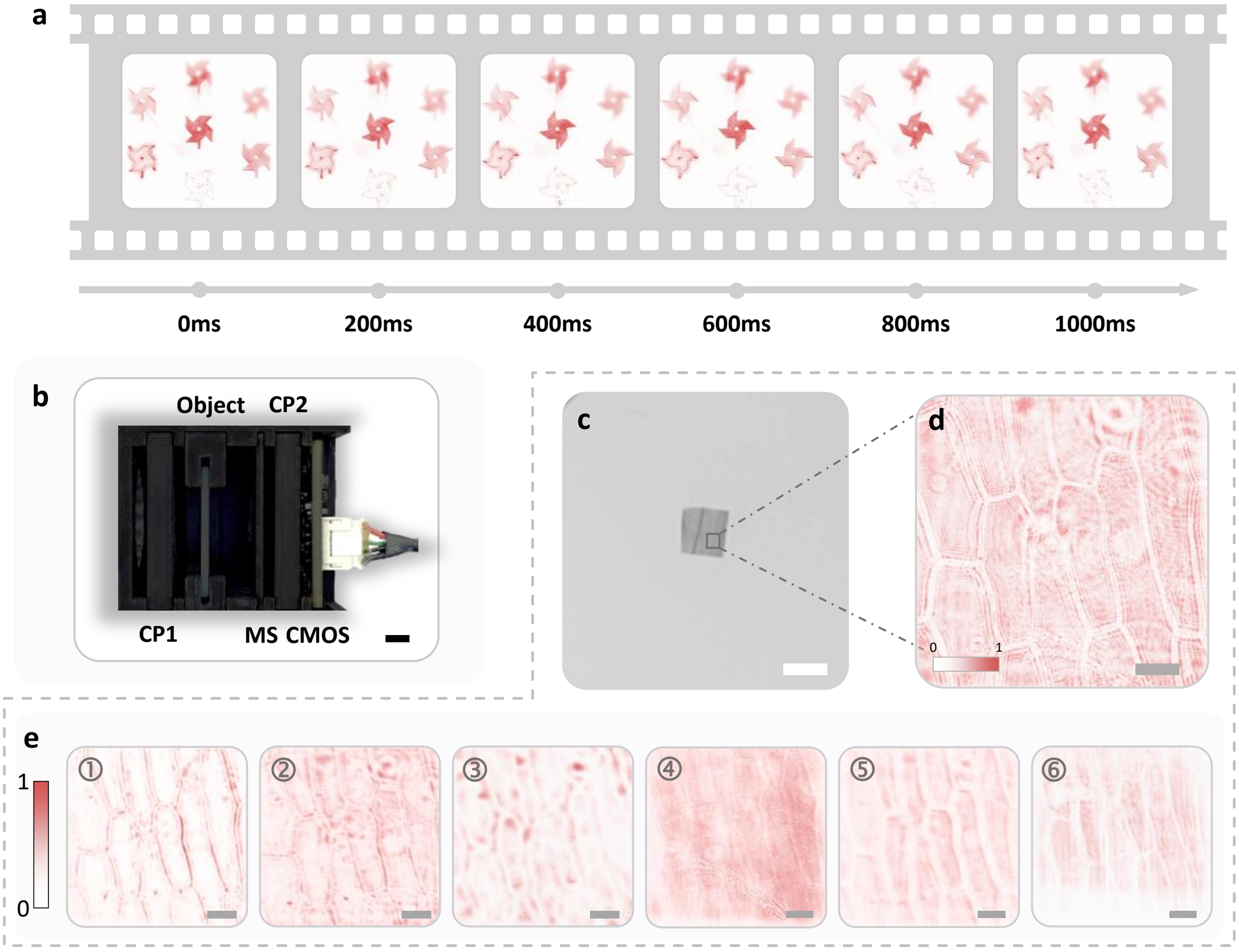

**Figure 5. Dynamic target processing, compact system integration, and biological specimen image processing.** (a) Experimental demonstration of real-time image processing of dynamic targets. The ultrashort processing latency of all-optical image processing enables high-frame-rate image processing performance in each processing channel. (b) Integrated all-optical image processing device and component layout. Scale bars: 5 mm. (c) and (d) are the optical microscope image and bright field imaging result of onion epidermal cells, respectively. Scale bars: 2 mm in (c) and 30 μm in (d). (e) Figure ①–⑥ show the results of onion epidermal cells processed by the multifunctional image-processing metasurface for edge detection, edge enhancement, noise-robust edge detection, denoising, embossed rendering, and motion blur simulation, respectively. Scale bars: 30 μm.